\documentclass[letterpaper]{article}
\usepackage{aaai2027}
\usepackage[hyphens]{url}
\usepackage{graphicx}
\usepackage{natbib}
\usepackage{caption}
\usepackage{amsmath}
\usepackage{amssymb}
\usepackage{booktabs}
\usepackage{multirow}
\title{VESPA: Voice-flexible Ensemble Separation via Pitch-informed Analysis}
\author{
    Junyoung Koh\textsuperscript{\rm 1,2,7}\quad
    Jungwoo Kim\textsuperscript{\rm 2,7}\quad
    Thomas Sesmat\textsuperscript{\rm 3,4,7}\quad
    Zeynel Tok\textsuperscript{\rm 5,7}\quad
    Carl S. Kim\textsuperscript{\rm 6,7}
}
\affiliations{
    \textsuperscript{\rm 1}University of Michigan,
    \textsuperscript{\rm 2}Yonsei University,
    \textsuperscript{\rm 3}Deezer Research\\
    \textsuperscript{\rm 4}LTCI, T\'el\'ecom Paris, Institut Polytechnique de Paris\\
    \textsuperscript{\rm 5}University of Oxford,
    \textsuperscript{\rm 6}Seoul National University,
    \textsuperscript{\rm 7}MAAP
}
      
\begin{document}
\maketitle

\begin{abstract}
Separating individual singers from a vocal ensemble is challenging due to their shared timbre and extensive overlap in pitch and harmonics. Most separators are agnostic to the pitch and identity of each voice, while pitch-conditioned systems typically require externally supplied pitch contours or fixed voice assignments. We introduce \textbf{VESPA}, a transcribe-then-separate framework that repurposes the identity-consistent pitch slots of a frozen voice-flexible multi-pitch estimator to guide waveform reconstruction. VESPA converts each predicted $F_0$ trajectory into a harmonic prior and refines it with a lightweight temporal mask head operating on the mixture STFT. The system outputs per-voice pitch, activity, timbre embeddings, and waveforms while training only a 3.6 million parameter separation head. On the jaCappella test songs, VESPA achieves a mean per-voice SI-SDR of 8.9\,dB, comparable to an in-domain TF-GridNet baseline overall while increasingly outperforming it as the number of voices grows. VESPA also estimates the number of active sources without oracle knowledge and is preferred over TF-GridNet in a MUSHRA listening test by 8.5 points on average.
\end{abstract}

\begin{links}
\link{Project page}{https://junst.github.io/VESPA/}
\link{Code}{https://github.com/Junst/VESPA}
\end{links}

\section{Introduction}
Multi-singer recordings, from soprano, alto, tenor and bass (SATB) choirs to pop harmonies, are common in recorded music, yet separating their individual voices remains challenging. Unlike mixtures of different instruments, vocal ensembles contain sources with similar acoustic characteristics that often overlap in pitch and harmonic structure~\citep{petermann2020deep}. This ambiguity becomes particularly severe during unisons, octave doublings, and other passages with closely overlapping pitches. Current music separation typically treats vocals as a single source, while speech separation is designed to separate multiple speakers rather than multiple simultaneously singing voices.

Previous work has used pitch conditioning to distinguish overlapping singing voices, but these systems typically require externally supplied $F_0$ trajectories or assume fixed SATB assignments. However, in real recordings, neither is given: the number of singers varies, their parts are not known in advance, and each separated output must follow the same voice even when voices cross or briefly fall silent. A separator for vocal ensembles therefore has to find how many voices are present and which pitch belongs to which voice from the mixture alone.

We introduce \textbf{VESPA}, \emph{\textbf{V}oice-flexible \textbf{E}nsemble \textbf{S}eparation via \textbf{P}itch-informed \textbf{A}nalysis}, a transcribe-then-separate framework that uses a voice-flexible multi-pitch estimator to infer the structure of individual voices before waveform reconstruction. The estimator organizes its predictions into identity-consistent slots, each providing an $F_0$ trajectory, voicing activity, and a timbre embedding for a detected voice. VESPA uses these aligned per-voice representations to guide the reconstruction of the corresponding sources without requiring externally supplied pitch contours or fixed voice assignments.

Across in-domain, unknown-count, perceptual, and cross-corpus settings, VESPA improves most over blind baselines as vocal polyphony grows, and our analyses trace what it still gets wrong to $F_0$ accuracy, near-unison configurations, and magnitude-mask estimation rather than to the slot-to-source formulation itself.

Our contributions are as follows:
\begin{itemize}
    \item \textbf{Structured slot-to-source transfer.}
    We formulate the identity-consistent pitch slots of a voice-flexible transcription model as a reusable conditioning interface for reconstructing a variable number of vocal sources.

    \item \textbf{Pitch-informed variable-cardinality separation.}
    Reusing frozen transcriber features with a 3.6\,M-parameter head improves over a matched blind control, with larger gains at higher polyphony, while the harmonic prior binds each output to its pitch slot and the head estimates the active source count.

    \item \textbf{Mechanistic and cross-corpus evaluation.}
    We show that the trained head depends on identity-consistent per-slot pitch assignments rather than on the unordered set of active $F_0$ values, and we evaluate reference-free voice tracking and transfer of the head to four choir datasets.
\end{itemize}

\section{Related Work}

\paragraph{Blind source separation.}
General-purpose music separators decompose a mixture into a fixed set of instrument classes using waveform or time--frequency architectures such as Demucs and band-split transformers \cite{defossez2019music,rouard2023hybrid,luo2023bsrnn,lu2024music}, treating an entire vocal ensemble as one vocal source. Speech separation is more closely related to our setting: deep clustering assigns time--frequency bins to speakers through learned embeddings \cite{hershey2016wsj0mix}, Conv-TasNet, SepFormer, and TF-GridNet separate speakers directly from a mixture, and attractor- and recursive-decoding approaches accommodate an unknown number of sources \cite{luo2019convtasnet,subakan2021sepformer,wang2023tfgridnet,nachmani2020voice}. Vocal ensembles, however, contain sustained, highly correlated sources with overlapping pitch and less discriminative timbral cues. SepACap \cite{lanzendorfer2025source} adapts a waveform separator to variable-size a cappella mixtures.

\paragraph{Informed source separation.}
Musical structure can reduce the ambiguity caused by overlapping sources \cite{richard2024model}. Classical approaches use source--filter models and score-informed non-negative matrix factorization \cite{durrieu2010source}, differentiable source--filter models separate vocal ensembles from $F_0$ estimates without isolated training stems \cite{schulzeforster2023unsupervised}, while more recent neural systems condition separation on fundamental-frequency trajectories. One system conditions a U-Net~\citep{ronneberger2015unet} on externally supplied $F_0$ contours for fixed SATB parts \cite{petermann2020deep}, whereas another jointly estimates singing pitch and separates a lead voice using a neural harmonic-structure renderer \cite{nakano2019joint}. These methods demonstrate the utility of pitch conditioning, but they assume externally supplied contours, fixed voice assignments, or source-generation mechanisms specialized to a particular vocal role.

\paragraph{Multi-pitch estimation.}
Multi-pitch estimation for polyphonic music and vocal ensembles has largely followed two lines of input representation: deep salience methods built on the HCQT \cite{bittner2017deep,cuesta2020multiple}, and multi-resolution, log-frequency representations derived from the FFT \cite{dressler2006sinusoidal,cheuk2020impact}. For vocal ensembles, a linear-frequency STFT input has been shown to outperform the HCQT at lower cost \cite{koh2026revisitinginputtimefrequencyrepresentations}.

\paragraph{Slot-based and structured representations.}
A recurring idea across modalities is to let a fixed pool of latent units bind to a variable number of entities in the input. Slot Attention learns object-centric slots that compete for input features through iterative attention, so each slot settles on one entity without entity-level supervision \cite{locatello2020object}. DETR casts detection as set prediction, matching a fixed set of learned queries to a variable number of targets with a Hungarian assignment \cite{carion2020end}, and Perceiver IO decouples a latent array from input and output size so that structured outputs are read out by querying that latent space \cite{jaegle2022perceiverio}. Permutation-invariant training (PIT) brings the same assignment principle to audio, where output channels are matched to sources whose order carries no meaning \cite{yu2017permutation}.

\section{Method}

\begin{figure*}[t]
\centering
\includegraphics[width=1.0\textwidth]{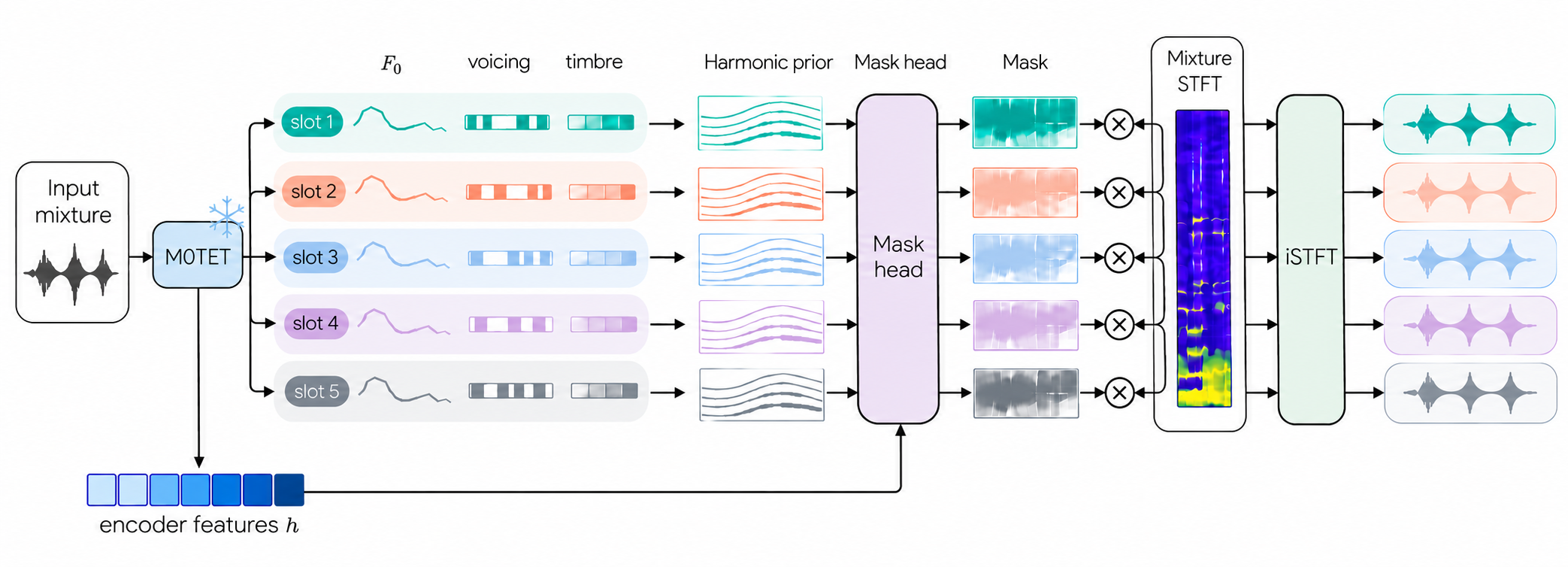}
\caption{The VESPA pipeline. A voice-flexible transcriber (M0TET) maps the mixture to per-slot $F_0$ trajectories, voicing, timbre, and shared encoder features. Each $F_0$ trajectory becomes a harmonic prior, which a trainable 3.6\,million-parameter mask head combines with the encoder features to predict a mask for each slot. The masks are applied to the mixture STFT, and an ISTFT returns per-voice waveforms.}
\label{fig:overview}
\end{figure*}

Figure~\ref{fig:overview} presents the VESPA pipeline.
A mixture waveform is first analyzed by a frozen voice-flexible multi-pitch estimator, which produces per-slot $F_0$ trajectories, voicing activity, timbre embeddings, and shared encoder features.
Each predicted $F_0$ trajectory is converted into a harmonic-comb prior.
A lightweight trainable mask head combines this prior with the shared encoder features to estimate a real-valued mask for each slot on a linear mixture STFT.
The masked STFTs are then transformed back to the waveform domain using an inverse STFT.

\subsection{Transcriber Architecture}

The transcription backbone is M0TET~\citep{koh2026m0tetroleagnosticmultipitchestimation}, a voice-flexible slot-based multi-pitch estimator.
Its input is a multi-scale pitch-quantized STFT (PQ-STFT), obtained by re-indexing linear-frequency STFT bins onto a logarithmic pitch grid of 20 cents, computed with windows of 4096 and 16384 samples at a shared hop of 256 samples so that time and frequency resolution are traded off across scales.
A trunk of 12 Conformer blocks~\citep{gulati2020conformer} then feeds a slot head that predicts, for each 5 of \(V_{\max}\) interchangeable slots, pitch logits over the pitch grid and an inactive class, a voicing logit, and a 64-dimensional timbre embedding, from which we read a per-slot $F_0$ trajectory \(f_v(t)\) that is inactive whenever slot \(v\) is unvoiced.
Architecture and training details are given in M0TET~\citep{koh2026m0tetroleagnosticmultipitchestimation}.

A slot corresponds to one output channel that is assigned to at most one singing voice within a recording.
A mixture containing up to \(V_{\max}\) voices is represented by activating the corresponding number of slots, while the remaining slots stay inactive.
The assignment between slots and voices is learned through permutation-invariant supervision on per-voice pitch targets, together with a contrastive objective on the timbre embeddings.
This training encourages each active slot to remain associated with the same voice over time without requiring singer-identity or voice-type labels.
VESPA reuses this temporal slot consistency as the conditioning interface for source reconstruction.

\paragraph{Input representation.}
The PQ-STFT and the reconstruction STFT come from the same FFT and share the hop. The shared grid lets VESPA analyze on a pitch-aligned representation while estimating masks on an invertible linear STFT, an alignment that a constant-Q front end would not provide as cleanly. Another benefit of the PQ-STFT is its low cost, since it only re-indexes an existing FFT.

\paragraph{Supervision of the transcriber.}
The transcription backbone is pretrained on 4{,}456 multi-singer and solo records with per-voice $F_0$ and voicing targets automatically extracted from isolated stems with RMVPE~\citep{wei2023rmvpe}, under permutation-invariant pitch cross-entropy and voicing binary cross-entropy.
A contrastive timbre objective encourages embeddings from the same voice to remain close while separating embeddings associated with different voices, and no manual singer-identity or voice-type labels are used at any stage.

\subsection{Harmonic Prior and Learned Mask Head}

Let \(X(t,\omega)\in\mathbb{C}\) denote the linear STFT of the mixture, computed using 2048 of \(n_{\mathrm{fft}}\) and a hop size of 256 samples.
For each active slot \(v\), we construct a soft harmonic-comb prior from its predicted $F_0$ trajectory \(f_v(t)\):
\begin{equation}
M_v(t,\omega)
=
\sum_{k=1}^{H}
\exp\left(
-\frac{\left(\omega-kf_v(t)\right)^2}{2\sigma_k^2}
\right),
\label{eq:harmonic_prior}
\end{equation}
with
\begin{equation}
\sigma_k
=
\max\left(\sigma_0,\rho k f_v(t)\right),
\end{equation}
where \(k\) indexes the first \(H\) harmonics and \(\sigma_k\) is the width of the \(k\)-th Gaussian. We use 20 harmonics, a relative bandwidth \(\rho\) of $0.03$ and a minimum width \(\sigma_0\) of 30\,Hz, with \(\omega\), \(f_v\) and \(\sigma_k\) in Hz. Harmonics above the Nyquist frequency contribute only their Gaussian tails.
The frequency-dependent bandwidth \(\sigma_k\) broadens the prior at higher harmonics.
For an inactive or unvoiced slot, the prior is set to zero.

The trainable mask head receives the encoder representation \(\mathbf{h}\in\mathbb{R}^{T\times d}\), which is shared across all slots.
A residual bidirectional LSTM~\citep{hochreiter1997lstm,schuster1997brnn} first adds separation-specific temporal context that the frozen pitch-estimation backbone does not provide, letting each mask estimate draw on neighboring frames when harmonic components overlap or the target voice is locally ambiguous.
A single projection then maps the contextualized features to logits for all slots jointly,
\[
\mathbf{G}(\mathbf{h})\in\mathbb{R}^{T\times V_{\max}\times F},
\]
where \(F\) is the number of STFT frequency bins.
The mask for slot \(v\) combines the \(v\)-th logit map with that slot's harmonic prior:
\begin{equation}
\widehat{M}_v
=
\operatorname{sigmoid}
\left(
\mathbf{G}(\mathbf{h})_v
+
\beta \log(M_v+\epsilon)
\right),
\label{eq:mask}
\end{equation}
where \(\beta\) is a learned scalar controlling the contribution of the harmonic prior and \(\epsilon\) ensures numerical stability.
The shared representation \(\mathbf{h}\) carries no slot-specific information. The joint projection \(\mathbf{G}\) can still produce different logits for different slots, but only the harmonic prior \(M_v\) ties slot \(v\) to a particular predicted pitch trajectory. Consequently, each output is associated with the voice transcribed in the same slot through its prior, which motivates the intervention experiments in Section~\ref{sec:slot_ablation}.
For an inactive or unvoiced slot the prior is zero, so the prior term reduces to the constant \(\beta\log\epsilon\), $-22.6$ for the learned $\beta{=}1.23$, a strong negative bias that drives \(\widehat{M}_v\) toward zero and gates the slot off.

\begin{figure*}[t]
\centering
\includegraphics[width=0.98\textwidth]{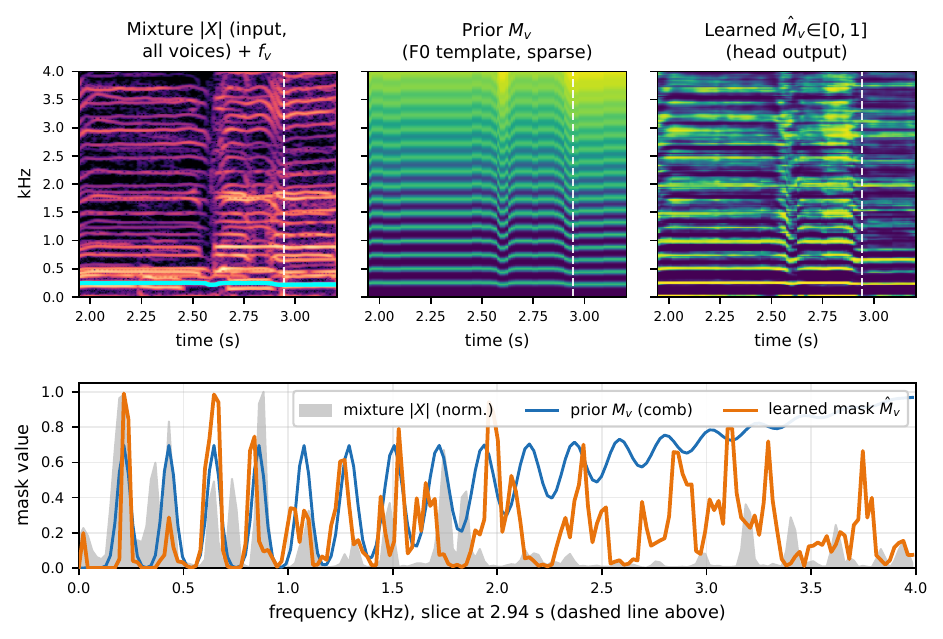}
\caption{From comb to mask, for one voice of an unseen four-part mixture (0--4\,kHz). Top: the mixture log-magnitude with the predicted $F_0$ overlaid, the harmonic comb prior $M_v$, and the learned mask $\hat{M}_v$. Bottom: the frequency slice at the dashed line above, taken at the voiced frame whose harmonic energy is strongest, where the sparse comb (blue) is refined by the head into a smoother, energy-aware mask (orange) that suppresses non-harmonic content. The head turns a pitch hypothesis into a separation mask. Masking and inversion share the same invertible linear STFT grid, which keeps the transfer from pitch hypothesis to waveform simple.}
\label{fig:prior_to_mask}
\end{figure*}

The final mask is real-valued and bounded within \([0,1]\).
The estimated complex STFT for slot \(v\) is
\begin{equation}
\widehat{S}_v(t,\omega)
=
\widehat{M}_v(t,\omega)X(t,\omega),
\end{equation}
so the reconstruction reuses the mixture phase.
The separated waveform is obtained by
\begin{equation}
\widehat{s}_v
=
\operatorname{ISTFT}\left(\widehat{S}_v\right).
\end{equation}
The prior thus marks the frequency regions compatible with the predicted $F_0$ trajectory and the learned head adapts that sparse template to the observed mixture energy, which Figure~\ref{fig:prior_to_mask} illustrates.

\subsection{Training}
We train the separation head with utterance-level permutation-invariant~\citep{kolbaek2017multitalker} SI-SDR~\citep{leroux2019sdr}. For each mixture, the predicted slot waveforms are matched to the active reference voices using the Hungarian algorithm~\citep{kuhn1955hungarian} to maximize the total SI-SDR. The loss is then the negative mean SI-SDR over the matched pairs:
\begin{equation}
\mathcal{L}_{\mathrm{sep}}
=
-
\frac{1}{V}
\max_{\pi\in\Pi(V_{\max},V)}
\sum_{i=1}^{V}
\operatorname{SI\mbox{-}SDR}
\left(
\widehat{s}_{\pi(i)},s_i
\right),
\label{eq:pit_sisdr}
\end{equation}
where \(\Pi(V_{\max},V)\) denotes the set of injective assignments from the \(V\) references to the \(V_{\max}\) output slots.

All parameters of the voice-flexible transcriber remain frozen throughout training. The harmonic prior supplies the mask head with a structured estimate of the target spectral locations, and the trainable head learns to adapt this estimate to the observed mixture.

\section{Experiments}
\subsection{Setup}
\paragraph{Data.}
Mixtures are formed by summing time-aligned isolated stems from the same song, which gives exact per-voice references, as summarized in Table~\ref{tab:data}. We train on 1{,}220 multilingual a~cappella mixtures drawn from jaCappella~\citep{yoshii2023jacappella}, with 30 Japanese songs of two to five voices outside its official test set, and ACappellaSet, with 47 songs. We evaluate on the 10 official jaCappella vocal-ensemble-separation test songs, forming every mixture of two to five of the five melodic parts (lead, soprano, alto, tenor and bass), 260 mixtures in total. The test songs are unseen to the complete system, including the frozen transcriber. For cross-corpus evaluation we additionally use the studio-recorded Choral Singing Dataset (CSD)~\citep{cuesta2018csd}, the Cantoria vocal quartet~\citep{cuesta2022cantoria}, the Dagstuhl ChoirSet~\citep{rosenzweig2020dagstuhlchoirset} and the ESMUC choir dataset~\citep{cuesta2022thesis}, whose parts are sections of several singers. CSD and Cantoria are part of the pool on which the frozen transcriber was trained, so they are out-of-domain only for the separation head, while Dagstuhl and ESMUC are unseen by every model. Their close-mic stems contain some bleed, which lowers every score, including the oracle ceiling{} (Appendix~\ref{app:dagstuhl}).

\begin{table}[t]
\centering
\small
\setlength{\tabcolsep}{4.5pt}
\begin{tabular}{@{}lccc@{}}
\toprule
Corpus & Songs & Mixtures & Voices \\
\midrule
\multicolumn{4}{@{}l}{\emph{Train}}\\
jaCappella & 30 & 780 & 2--5 \\
ACappellaSet & 47 & 440 & 2--4 \\
\midrule
\multicolumn{4}{@{}l}{\emph{Evaluation (in-domain)}}\\
jaCappella (test songs) & 10 & 260 & 2--5 \\
\midrule
\multicolumn{4}{@{}l}{\emph{Evaluation (cross-corpus)}}\\
CSD & 3 & 30 & 2--5 \\
Cantoria & 14 & 154 & 2--4 \\
Dagstuhl & 2 & 165 & 2--4 \\
ESMUC & 3 & 220 & 2--4 \\
\bottomrule
\end{tabular}
\caption{Data. Training and in-domain evaluation mixtures are within-song sums of aligned stems, while the cross-corpus datasets are unseen by the separation head.}
\label{tab:data}
\end{table}

\paragraph{Training and evaluation.}
The frozen transcriber runs on the 44.1\,kHz multi-scale PQ-STFT, while masking and reconstruction use a linear STFT with 2048 of $n_\text{fft}$ and hop $256$, matched to the model frame rate. The head is trained on 6-second segments with AdamW~\citep{loshchilov2019adamw} at learning rate $3{\times}10^{-4}$, weight decay $10^{-4}$, and gradient clipping at 1.0, under utterance-level permutation-invariant SI-SDR. At evaluation, we split each mixture into consecutive 30-second segments, 494 for the 260 jaCappella test mixtures, scoring a final remainder of at least 15 seconds as its own segment and merging a shorter one into the preceding segment so that every recording is scored in full, and report per-source SI-SDR after Hungarian-matching the 5 of $V_{\max}$ slots to the active ground-truth voices, which is the standard PIT assignment, and we apply the same matching to every baseline. Scoring every reference voice, with a missed voice at its mixture SI-SDR, gives $1.6$, $4.0$ and $-1.5$\,dB on jaCappella for ConvTasNet, SepFormer and HTDemucs. The overall score averages sources within each segment and then all segments equally. All trained models are evaluated at their final epoch, with no checkpoint selection on evaluation data. Unless noted, baselines are run at their native rates and resampled to 44.1\,kHz for scoring.

\subsection{Main results}
\label{sec:results}
Table~\ref{tab:main} reports SI-SDR on jaCappella mixtures unseen to the complete system and on four choir datasets. We compare against two groups of baselines. The first group is blind separators: the pretrained speech models ConvTasNet and SepFormer, the music separator HTDemucs, the released a~cappella separator of ACappellaSet~\citep{pan2025acappellaset} trained only on its Seagull-K recordings, and an in-domain-trained TF-GridNet. Alongside these we report VESPA without pitch, an internal blind control that trains VESPA's backbone end-to-end for separation, matching its size but removing the pitch conditioning. Two comb masks, which apply the harmonic-comb prior of Eq.~(\ref{eq:harmonic_prior}) directly as a Wiener-style mask, without the learned head, are reported by voice count in Table~\ref{tab:f0byv}. One uses the model’s predicted $F_0$, while the other uses stem-derived $F_0$ estimated with RMVPE. These baselines isolate the contribution of the harmonic prior itself. The second group consists of the ideal ratio mask (IRM) and phase-sensitive mask (PSM), which serve as oracle ceilings.

\begin{table*}[t]
\centering
\small
\setlength{\tabcolsep}{4.2pt}
\begin{tabular}{@{}lccccc@{\quad}cccc@{}}
\toprule
& \multicolumn{5}{c}{jaCappella test songs} & \multicolumn{4}{c}{Cross-corpus} \\
\cmidrule(lr){2-6}\cmidrule(lr){7-10}
Method & all & $V$2 & $V$3 & $V$4 & $V$5 & CSD & Cantoria & Dagstuhl & ESMUC \\
\midrule
\multicolumn{10}{@{}l}{\emph{blind (no pitch)}}\\
ConvTasNet~\citep{luo2019convtasnet} & 3.4 & 7.6 & 1.9 & $-0.8$ & $-2.3$ & $-0.3$ & 1.6 & 2.9 & $-1.2$ \\
SepFormer~\citep{subakan2021sepformer} & 6.1 & 12.9 & 3.0 & 0.1 & $-1.5$ & 2.1 & \textbf{8.1} & \textbf{5.9} & 0.9 \\
HTDemucs~\citep{rouard2023hybrid} & 3.9 & 7.2 & 2.7 & 0.7 & $-0.5$ & $-0.6$ & 2.1 & 1.6 & 1.9 \\
ACappellaSet HTDemucs (SK)~\citep{pan2025acappellaset} & 5.4 & 8.4 & 4.7 & 2.0 & $-0.3$ & $-0.5$ & 3.2 & 2.0 & 1.0 \\
TF-GridNet~\citep{wang2023tfgridnet} & 8.5 & \textbf{13.1} & 7.6 & 3.0 & $-0.4$ & 0.5 & 5.5 & 3.6 & 0.9 \\
VESPA without pitch & 7.2 & 11.7 & 6.0 & 2.3 & $-0.1$ & $-0.1$ & 3.5 & 4.0 & 2.2 \\
\midrule
\multicolumn{10}{@{}l}{\emph{pitch-informed}}\\
\textbf{VESPA (ours)} & \textbf{8.9} & 12.6 & \textbf{7.9} & \textbf{4.9} & \textbf{1.9} & \textbf{3.0} & 6.9 & 4.5 & \textbf{2.7} \\
\midrule
\multicolumn{10}{@{}l}{\emph{oracle ceilings}}\\
IRM~\citep{wang2014training} & 15.2 & 17.8 & 14.3 & 12.4 & 11.1 & 9.3 & 13.3 & 10.6 & 10.8 \\
PSM~\citep{erdogan2015phase} & 16.1 & 18.6 & 15.2 & 13.4 & 12.2 & 10.4 & 14.1 & 11.8 & 12.0 \\
\bottomrule
\end{tabular}
\caption{Per-source SI-SDR (dB), Hungarian-matched, at the final training epoch of every trained model, with $V$ the voice count. Every column averages all 30-second segments, which together cover each full recording. Cross-corpus columns: CSD and Cantoria are unseen to the separation head but in the transcriber's training pool, and Dagstuhl and ESMUC are unseen by every model.{} The per-voice-count cross-corpus breakdown is in Table~\ref{tab:xcorpus_full}.}
\label{tab:main}
\end{table*}

\paragraph{Comparison with in-domain blind separation.}
On clean two-voice mixtures, TF-GridNet and the dedicated two-source speech separator SepFormer perform best. Across all voice counts, VESPA achieves a mean per-voice SI-SDR of $8.9$\,dB, comparable to $8.5$\,dB for the in-domain TF-GridNet baseline. The gap widens as the ensemble grows: VESPA matches TF-GridNet at three voices and leads by $1.9$\,dB at four and $2.3$\,dB at five. At four voices the pretrained speech separators are already near or below $0$\,dB while TF-GridNet still holds $3.0$\,dB, and at five voices every blind separator falls below $0$\,dB, whereas VESPA remains positive throughout, as shown in Table~\ref{tab:main}. Paired over the ten test songs (exact sign-flip test, bootstrap 95\% CI), the gains at four and five voices are significant ($[1.05, 2.31]$\,dB, $p{=}0.002$; $[1.72, 3.06]$\,dB, $p{=}0.002$), while the overall difference ($[-0.24, 0.63]$\,dB, $p{=}0.35$) and TF-GridNet's lead at two voices ($p{=}0.051$) are not. The released ACappellaSet separator, a fixed-role a~cappella model trained on other recordings, reaches $5.4$\,dB and stays below VESPA on every corpus.

As shown in Table~\ref{tab:f0byv}, at five voices the comb mask built from stem-derived $F_0$ reaches $2.4$\,dB, compared with $1.9$\,dB for the learned head using predicted $F_0$. This gap suggests that transcription errors become an important bottleneck in dense polyphony.

\paragraph{Effect of transcription features.}
As shown in Table~\ref{tab:main}, VESPA outperforms its architecture-matched blind counterpart, trained end-to-end without pitch ($7.2$\,dB), at every voice count, showing that the frozen transcription features provide useful structure for separation beyond the shared architecture alone. The explicit prior instead binds each output to its pitch slot (Section~\ref{sec:slot_ablation}). The advantage increases with polyphony, where overlapping voices make blind separation increasingly difficult.

\subsection{Active-slot estimation}
\label{sec:count}
Since unmatched slots are not scored, a model could inflate its score by emitting audio on every slot. We therefore check whether the active slots recover the voice count without knowing $V$: a slot is active when its output RMS exceeds $0.15\times$ the loudest slot's{} (Appendix~\ref{app:count_sensitivity}). VESPA's count is exact on $96\%$ of segments, 19 of the 1{,}425 voices are missed and no active slot is spurious, and scoring only the active slots gives $8.6$\,dB against $8.9$\,dB with all slots matched. TF-GridNet and VESPA without the prior, by contrast, leave sound on their spare outputs and get the count right on only $4\%$ of segments.

\subsection{Ablations}
\label{sec:slot_ablation}
Among mask-head choices, the temporal module is the largest single lever, and removing the residual BiLSTM costs $0.6$\,dB. The harmonic prior behaves differently. Averaged over three training seeds, a head trained without it on the same frozen features reaches $8.85{\pm}0.06$\,dB against $8.95{\pm}0.04$\,dB, so the prior does not improve overall SI-SDR. Its effect on SI-SDR depends on polyphony: adding it costs $0.27$\,dB at two voices ($p{=}0.02$), changes little at three ($+0.17$\,dB, $p{=}0.08$), and gains $0.55$\,dB at four voices ($p{=}0.004$) and $0.95$\,dB at five ($p{=}0.01$). Its main contribution is binding. Without it, the head still learns slot-specific outputs through $\mathbf{G}(\mathbf{h})$, but their order need not match the transcriber's slots. A pitch-based and an SI-SDR-based assignment of slots to references agree on $88\%$ of sources with the prior and on $18$--$24\%$ without it, and scoring each waveform under the pitch assignment gives $8.5$\,dB with the prior against $-12.4$ to $-4.5$\,dB without it. Without the prior, exact-count accuracy also falls from $96\%$ to $4\%$. Reference-free timbre tracking reaches a purity of $0.89$ with the prior and $0.63$--$0.72$ without it.

\paragraph{Dependence on identity-consistent slot conditioning.}
We modify the harmonic prior fed to the trained head at evaluation time, as shown in Table~\ref{tab:slot}.
Sharing the union of all predicted $F_0$ combs across slots preserves the available pitch information but removes its association with individual voices. SI-SDR then falls from $8.9$ to $6.4$\,dB, matching the $6.4$\,dB obtained without a harmonic prior.
Randomly reassigning the predicted $F_0$ trajectories across slots reduces SI-SDR further, reaching $1.1$\,dB under frame-wise and $-2.7$\,dB under block-wise permutation.
The prior enters after the BiLSTM and the projection, and the shared union also changes the gating and scale of the bias, so Table~\ref{tab:slot} shows how strongly the trained head depends on consistent per-slot conditioning rather than isolating a temporal-binding mechanism.

\begin{table}[t]
\centering
\small
\setlength{\tabcolsep}{3pt}
\begin{tabular}{@{}lccccc@{}}
\toprule
Prior condition & all & $V$2 & $V$3 & $V$4 & $V$5 \\
\midrule
\textbf{Per-slot $F_0$ (VESPA)} & \textbf{8.9} & 12.6 & 7.9 & 4.9 & 1.9 \\
\midrule
Union of all slot $F_0$s & 6.4 & 10.7 & 5.2 & 1.8 & $-1.1$ \\
No prior & 6.4 & 10.5 & 5.3 & 2.1 & $-0.9$ \\
Frame-wise slot permutation & 1.1 & 1.9 & 1.3 & $-0.3$ & $-2.8$ \\
Block-wise slot permutation & $-2.7$ & $-2.4$ & $-2.4$ & $-3.2$ & $-5.3$ \\
\bottomrule
\end{tabular}
\caption{Slot-conditioning ablation. Only the harmonic prior supplied to the trained head is modified at test time. SI-SDR (dB) over all 494 30-second segments of the 260 jaCappella test mixtures. Permutations reassign the predicted $F_0$ trajectories across slots per frame or per 0.5-second block.}
\label{tab:slot}
\end{table}

\subsection{Reference-free identity tracking}
Across a long recording, the per-window slot index is not guaranteed to be consistent. Clustering the per-slot timbre embeddings across 10-second windows with spherical $k$-means, given a supplied source count, re-links each voice into a single track and recovers oracle separation to within $1.1$\,dB at $0.89$ purity, using no identity labels{} (Appendix~\ref{app:deploy}).

\subsection{Cross-corpus transfer}
As shown in Table~\ref{tab:main}{} and Table~\ref{tab:xcorpus_full}, the same polyphony pattern holds out of domain: the speech separators again lead at two voices on CSD, Cantoria and Dagstuhl but reverse beyond them, and VESPA stays positive across $2,3$ and $4$ of $V$ on all four datasets. On Dagstuhl, unseen by every model, VESPA leads SepFormer by $0.7$ and $1.9$\,dB at three and four voices. On Cantoria, the a~cappella separator SepACap~\citep{lanzendorfer2025source} reaches $0.7$\,dB.

\subsection{Perceptual quality}
\label{sec:perception}
\begin{figure}[t]
\centering
\includegraphics[width=0.82\columnwidth]{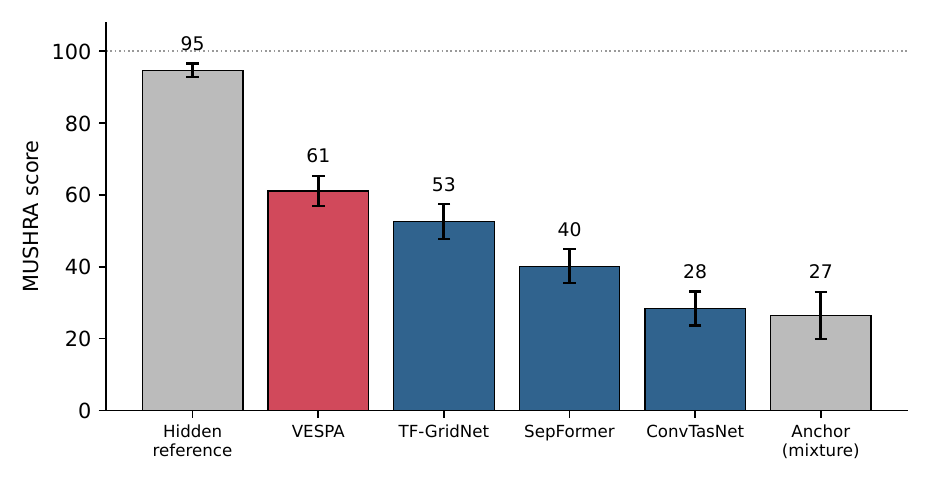}
\caption{MUSHRA perceptual quality (0--100, $n{=}11$ raters, fifteen mixtures, six conditions, mean $\pm$ SEM). VESPA is the highest-rated separator, above the in-domain TF-GridNet ($p{=}0.007$) and well above SepFormer and ConvTasNet. The hidden reference ($\approx$95) and mixture anchor ($\approx$27) validate the test.}
\label{fig:mushra}
\end{figure}

In a MUSHRA-style~\citep{itu1534} test with eleven screened raters over fifteen mixtures{} (protocol in Appendix~\ref{app:mushra_protocol}), VESPA rates above the in-domain TF-GridNet and the speech separators, as shown in Figure~\ref{fig:mushra}, while the hidden reference and mixture anchor validate the test. The advantage is observed across all clean-reference datasets and is larger for three-voice mixtures than for two-voice mixtures{}
as detailed in Table~\ref{tab:mushra_corpus} and Appendix~\ref{app:mushra_byvoice}.
VESPA scores $61.1$ (95\% CI $[51.5, 71.4]$) against $52.6$ ($[41.1, 63.6]$) for TF-GridNet. On the two-voice subset, where outputs are available from all systems, VESPA leads by $5.4$ points, although the difference is not statistically significant with a $p$-value of $0.18$.

\subsection{Efficiency}
As shown in Table~\ref{tab:efficiency}, VESPA trains only a $3.6$ million-parameter head, against $5.8$ million for the end-to-end TF-GridNet, and runs $3.5$ times faster. VESPA runs faster than the pretrained speech separators SepFormer and ConvTasNet.

\begin{table}[t]
\centering
\small
\setlength{\tabcolsep}{4pt}
\begin{tabular}{@{}lccc@{}}
\toprule
Method & Params & Trained & RTF \\
\midrule
ConvTasNet & 5.0 & 0 & 0.0074 \\
SepFormer & 25.7 & 0 & 0.0064 \\
TF-GridNet & 5.8 & 5.8 & 0.0105 \\
\midrule
VESPA without pitch & 21.8 & 21.8 & $\approx$0.0018 \\
\textbf{VESPA} & 22.6 & \textbf{3.6} & 0.0030 \\
\bottomrule
\end{tabular}
\caption{Computational efficiency and parameter counts. ``Params'' reports total parameters and ``Trained'' reports parameters updated during separation training, both in millions. ConvTasNet and SepFormer are released pretrained models and are not retrained here. RTF is measured on a single GPU using 6-second mixtures, with lower values indicating faster inference.}
\label{tab:efficiency}
\end{table}

\subsection{Error analysis}
\label{sec:error_analysis}
Separation quality tracks $F_0$ accuracy, as expected if the harmonic prior drives the head. Table~\ref{tab:main} uses SI-SDR-based matching, whereas this analysis uses a shared pitch/audio slot assignment. Per-voice SI-SDR correlates at $0.68$ of $r$ with the transcriber's raw pitch accuracy (RPA@50c), and feeding the \emph{same} head a stem-derived $F_0$ comb raises SI-SDR by $0.9$\,dB on average and from $1.9$ to $3.8$\,dB at five voices, as shown in Table~\ref{tab:f0byv}, so a stronger pitch tracker is the most effective lever in dense polyphony. The transcriber also exceeds VoasCNN and VoasCLSTM in pitch F1@50c at every voice count ($.870$ vs.\ $.588$/$.654$), as shown in Table~\ref{tab:pitch_byv}. Separately, VESPA trails the IRM, which also reuses the mixture phase, so this gap is magnitude-mask error rather than phase error: the reference phase adds only $1.8$\,dB, whereas the gap to the IRM grows from $5.2$\,dB at two voices to $9.2$\,dB at five. A magnitude-bounded complex ratio mask~\citep{williamson2016complex} reaches $25.8$\,dB, the headroom left for complex-valued decoding.

\begin{table}[t]
\centering
\small
\begin{tabular}{@{}lcccc@{}}
\toprule
voices $V$ & 2 & 3 & 4 & 5 \\
\midrule
RPA@50c & 0.89 & 0.78 & 0.69 & 0.56 \\
\midrule
comb mask, pred.\ $F_0$ & 7.5 & 3.9 & 1.6 & $-1.3$ \\
comb mask, stem-derived $F_0$ & 8.6 & 5.4 & 3.7 & 2.4 \\
\textbf{VESPA} & 12.6 & 7.9 & 4.9 & 1.9 \\
VESPA, stem-derived $F_0$ & 13.2 & 8.8 & 5.9 & 3.8 \\
\bottomrule
\end{tabular}
\caption{$F_0$ accuracy and SI-SDR (dB) by voice count (all 1{,}425 voices in the 494 30-second segments of the 260 jaCappella test mixtures, final-epoch head). A comb mask applies the harmonic prior directly as a Wiener-style mask, without the learned head.}
\label{tab:f0byv}
\end{table}

\section{Limitations}
VESPA uses per-voice $F_0$ supervision that the blind baselines lack, though it is extracted automatically from the isolated stems used to train the supervised baselines, and the central finding is precisely that such automatically derived supervision yields a strong prior in high polyphony. VESPA's quality is bounded by the pitch tracker on vocal styles far from the training distribution, as shown in Table~\ref{tab:f0byv}. ConvTasNet and SepFormer are 8\,kHz speech models, but their collapse beyond two voices is architectural, and a shared 8\,kHz evaluation leaves the ranking unchanged.

The MUSHRA test uses eleven raters, and a larger panel would tighten the confidence intervals. jaCappella draws on a shared pool of 20 singers, so its test split is not singer- or lineup-disjoint. CSD and Cantoria are unseen to the separation head but belong to the transcriber's training pool, so on these two datasets the results measure transfer of the head rather than of the complete system. Dagstuhl and ESMUC are unseen by every model, but their references contain some inter-singer bleed.

\section{Conclusion}
We presented VESPA, a transcribe-then-separate framework for voice-flexible vocal ensemble separation. VESPA uses the identity-consistent pitch slots of a frozen multi-pitch estimator to guide waveform reconstruction, requiring only a 3.6 million-parameter separation head. On test songs unseen by the complete system, VESPA achieves a mean per-voice SI-SDR of 8.9\,dB, comparable to an in-domain TF-GridNet baseline overall and outperforming it by 2.3\,dB on five-voice mixtures. The framework also provides aligned per-voice pitch, voicing, timbre, and separated waveforms without requiring reference identities at inference. These results demonstrate that structured pitch representations can provide an effective interface between vocal transcription and source separation. The remaining gap to ideal-ratio-mask performance lies in magnitude-mask estimation, and the headroom of a bounded complex mask suggests complex-valued or time-domain decoding as a promising direction for future work.

\section*{Acknowledgements}
This research was supported by the Basic Science Research Program through the National Research Foundation of Korea (NRF) funded by the Ministry of Education (\mbox{RS-2025-25422688}), and an IITP grant funded by the Korean Government (MSIT) (No.\ \mbox{RS-2020-II201361}, Artificial Intelligence Graduate School Program, Yonsei University).

\bibliography{references}

\newpage

\providecommand{\mref}[1]{\ref{#1}}

\appendix
\setcounter{secnumdepth}{1}  
\section*{Appendix}

\section{Implementation and Reproducibility Details}
\label{app:repro}
This section collects the mask-head architecture and training settings needed to reproduce VESPA.

\paragraph{Harmonic prior.}
For each slot, we construct a harmonic comb $M_v(t,\omega)$ by placing unit-height Gaussians at the first 20 harmonics of the predicted $F_0$. The width of each Gaussian scales with its harmonic frequency, $\max(\rho k f_0,\sigma_0)$ of $\sigma$, using a relative bandwidth of $0.03$ and a minimum width of $30$\,Hz. The comb is gated by the slot's voicing activity, so inactive or unvoiced slots carry no harmonic preference. The harmonic comb enters the mask logits as an additive log-prior, $\beta\log(M_v+\epsilon)$, with $\epsilon$ set to $10^{-8}$. The learnable prior strength $\beta$ is initialized to $1.0$ and remains positive during training, converging to $1.23$, so an inactive slot receives a constant bias of $\beta\log\epsilon=-22.6$. Frequencies in Equation~(1) are in Hz, and harmonics above the Nyquist frequency contribute only their Gaussian tails.

\paragraph{Mask head.}
The mask head takes the final 256-dimensional features $h$ from the Conformer and adds separation-specific temporal context with a two-layer residual bidirectional LSTM. A slot-shared MLP projects the result into a linear-STFT mask for each of the five slots. For each slot, the harmonic prior is added to the predicted mask logits before the sigmoid, yielding a real-valued magnitude mask $\hat{M}_v$. The mask is applied to the mixture STFT, and the waveform $\hat{s}_v$ is reconstructed with the mixture phase through inverse STFT.

\paragraph{Training and selection.} The head is trained for $40$ epochs on $6$-second segments, batch size $8$, with AdamW at learning rate $3{\times}10^{-4}$, weight decay $10^{-4}$, and gradient clipping at $1.0$, under utterance-level permutation-invariant SI-SDR (Hungarian matching of the $V_{\max}$ slots to the active voices). The analysis STFT is the multi-scale PQ-STFT and the reconstruction STFT uses $2048$ of n\_{fft} , hop $256$. Validation SI-SDR on ten further jaCappella songs, held out from training and disjoint from the ten test songs, is logged every two epochs for monitoring only. It is not used to select checkpoints, hyperparameters or the active-slot threshold, and every reported number uses the final-epoch checkpoint, for VESPA and for every trained baseline. Reported numbers are from a single training run, except for the comparison between the full head and the head trained without the harmonic prior, which is repeated over three seeds and reported as mean $\pm$ standard deviation.

\paragraph{Baselines.} ConvTasNet and SepFormer are pretrained two-source speech separators run at $8$\,kHz and resampled for scoring. HTDemucs returns a single merged vocals stem, which is scored against its best-matching voice. Scored the same way, the unprocessed mixture reaches $3.7$\,dB at two voices on jaCappella, against $7.2$\,dB for HTDemucs, so its vocals stem is closer to a single voice than the mixture is; the mixture row of Table~\ref{tab:esmuc_mvox} instead scores the mixture against every voice. TF-GridNet and VESPA without pitch are trained in-domain on the same stems with 5 of $V_{\max}$ outputs under the same permutation-invariant SI-SDR objective. TF-GridNet~\citep{wang2023tfgridnet} uses four blocks with embedding dimension $48$, BLSTM hidden size $128$ and two attention heads ($5.8$\,M parameters) on a $16$\,kHz STFT ($512$-point FFT, hop $128$), with resampling from and to $44.1$\,kHz. It is trained for $60$ epochs on $4$-second segments, batch size $3$, with AdamW at learning rate $10^{-3}$, weight decay $10^{-4}$ and gradient clipping at $5$, with the same validation monitoring as VESPA and evaluated at its final epoch. VESPA without pitch has the same transcriber architecture and the same BiLSTM mask head as VESPA but is trained end-to-end from random initialization, with a trainable encoder and no transcription outputs or harmonic prior. Every method, including VESPA, is scored after the same Hungarian matching of its outputs to the active ground-truth voices, and a method that emits fewer sources than the mixture is matched on its available outputs.

\section{Dagstuhl ChoirSet and ESMUC Evaluation}
\label{app:dagstuhl}
The Dagstuhl ChoirSet~\citep{rosenzweig2020dagstuhlchoirset} is unseen by every model in this paper, including the transcriber. We use every SATB quartet take of the LI and TP pieces, eleven takes of the two LI quartets, their two overacted takes and two TP takes, and form all two-, three- and four-voice subsets of each quartet, for 165 mixtures. Each stem is the singer's headset microphone, or the dynamic microphone for the one soprano without a headset, and each mixture is the sum of its stems, scored on all 30-second segments as in the main evaluation. These close-mic stems contain some inter-singer bleed, so every reference also holds faint energy from the other singers. This lowers all scores on the corpus, including the IRM ceiling, but affects every system in the same way. The ESMUC choir dataset, also unseen by every model, records SATB sections of two to five singers per part with one close microphone each. We sum each section's microphones into a part stem and form all two-, three- and four-part subsets of its 28 takes, keeping the 220 mixtures of at least 15 seconds, scored in the same way. Its stems carry the same kind of bleed.

\section{Cross-Corpus Results by Voice Count}
\label{app:xcorpus_full}
The main text reports the corpus averages. The per-voice-count breakdown in Table~\ref{tab:xcorpus_full} shows the same polyphony pattern as in domain: the pretrained speech separators lead at two voices and reverse beyond them, while VESPA stays positive across $2,3$ and 4 of $V$ on all three corpora. Table~\ref{tab:esmuc_mvox} adds ESMUC, where VESPA leads at three and four parts, and MedleyVox~\citep{lee2023medleyvox}, whose two-voice pop vocals favour the dedicated two-source SepFormer.

\begin{table*}[t]
\centering
\small
\setlength{\tabcolsep}{2.4pt}
\begin{tabular}{@{}lccccc@{\quad}cccc@{\quad}cccc@{}}
\toprule
& \multicolumn{5}{c}{CSD} & \multicolumn{4}{c}{Cantoria} & \multicolumn{4}{c}{Dagstuhl} \\
\cmidrule(lr){2-6}\cmidrule(lr){7-10}\cmidrule(lr){11-14}
Method & all & $V$2 & $V$3 & $V$4 & $V$5 & all & $V$2 & $V$3 & $V$4 & all & $V$2 & $V$3 & $V$4 \\
\midrule
ConvTasNet~\citep{luo2019convtasnet} & $-0.3$ & 4.0 & 2.2 & $-1.1$ & $-2.0$ & 1.6 & 4.0 & $-0.9$ & $-2.9$ & 2.9 & 5.2 & 0.7 & $-1.8$ \\
SepFormer~\citep{subakan2021sepformer} & 2.1 & \textbf{10.9} & 4.3 & 0.3 & $-0.4$ & \textbf{8.1} & \textbf{13.8} & 2.0 & $-1.1$ & \textbf{5.9} & \textbf{9.0} & 2.6 & $-0.2$ \\
HTDemucs~\citep{rouard2023hybrid} & $-0.6$ & 2.8 & 0.4 & $-1.1$ & $-2.2$ & 2.1 & 3.3 & 0.9 & $-0.2$ & 1.6 & 3.0 & 0.1 & $-1.4$ \\
ACappellaSet (SK) & $-0.5$ & 5.4 & 7.1 & $-0.7$ & $-5.4$ & 3.2 & 5.3 & 1.3 & $-1.8$ & 2.0 & 3.7 & 0.5 & $-1.9$ \\
TF-GridNet~\citep{wang2023tfgridnet} & 0.5 & 8.4 & 4.3 & $-0.6$ & $-3.1$ & 5.5 & 9.0 & 2.1 & $-2.6$ & 3.6 & 5.9 & 1.5 & $-1.6$ \\
\midrule
comb mask, predicted $F_0$ & 1.8 & 6.5 & 4.2 & 1.6 & $-1.3$ & 5.0 & 6.6 & 3.5 & 1.7 & 3.3 & 4.3 & 2.4 & 1.1 \\
\textbf{VESPA} & \textbf{3.0} & 8.6 & \textbf{7.4} & \textbf{2.4} & \textbf{$-0.3$} & 6.9 & 8.9 & \textbf{5.0} & \textbf{2.8} & 4.5 & 5.8 & \textbf{3.3} & \textbf{1.7} \\
\midrule
\multicolumn{14}{@{}l}{\emph{oracle ceiling}}\\
IRM~\citep{wang2014training} & 9.3 & 14.0 & 14.7 & 9.3 & 5.1 & 13.3 & 14.9 & 11.7 & 9.9 & 10.6 & 12.3 & 9.0 & 7.2 \\
\bottomrule
\end{tabular}
\caption{Cross-corpus SI-SDR (dB) on the Choral Singing Dataset (CSD; 30 mixtures, 140 segments, of individual singers, four per SATB part, so every five-voice mixture includes two singers of the same part), the Cantoria vocal quartet (154 mixtures, 792 segments) and the Dagstuhl ChoirSet (165 mixtures, 770 segments, Appendix~\ref{app:dagstuhl}), final epoch for every trained model. CSD and Cantoria are unseen to VESPA's separation head but were part of the frozen transcriber's training pool, Dagstuhl is unseen by every model. Bold marks the best non-oracle value per column. Cantoria and Dagstuhl contain no five-voice mixtures, and the ``all'' columns average over all 30-second segments, so they can fall below the individual $V$ columns.}
\label{tab:xcorpus_full}
\end{table*}

\begin{table*}[t]
\centering
\small
\setlength{\tabcolsep}{6pt}
\begin{tabular}{@{}lcccc@{\qquad}ccc@{}}
\toprule
& \multicolumn{4}{c}{ESMUC} & \multicolumn{3}{c}{MedleyVox} \\
\cmidrule(lr){2-5}\cmidrule(lr){6-8}
Method & all & $V$2 & $V$3 & $V$4 & duet & unison & main/rest \\
\midrule
mixture & $-1.7$ & 0.0 & $-3.3$ & $-5.2$ & 0.0 & 0.0 & 0.0 \\
ConvTasNet & $-1.2$ & $-0.1$ & $-2.3$ & $-3.1$ & 4.2 & $-2.8$ & 1.3 \\
SepFormer & 0.9 & 2.1 & $-0.2$ & $-1.9$ & \textbf{9.6} & $-1.0$ & \textbf{3.3} \\
HTDemucs & 1.9 & 3.2 & 0.6 & $-0.7$ & 3.2 & \textbf{1.5} & 3.2 \\
ACappellaSet (SK) & 1.0 & 2.4 & $-0.4$ & $-2.6$ & 3.0 & $-3.1$ & 0.5 \\
TF-GridNet & 0.9 & 3.0 & $-1.2$ & $-3.5$ & 7.8 & 0.3 & 2.7 \\
VESPA without pitch & 2.2 & \textbf{4.6} & 0.0 & $-2.8$ & 5.9 & 0.1 & 1.8 \\
comb mask, pred.\ $F_0$ & 2.1 & 2.9 & 1.3 & 0.0 & 5.1 & 0.7 & 1.1 \\
\textbf{VESPA} & \textbf{2.7} & 3.7 & \textbf{1.8} & \textbf{0.4} & 6.5 & 0.8 & 1.2 \\
\midrule
IRM & 10.8 & 12.3 & 9.4 & 7.8 & 15.2 & 4.2 & 12.9 \\
\bottomrule
\end{tabular}
\caption{SI-SDR (dB) on ESMUC (220 section mixtures, 572 segments) and the three MedleyVox test sets (duet, 110 segments; unison, 185; main vocal versus the rest, 61), final epoch for every trained model. MedleyVox holds two-voice pop vocals, where pitch conditioning helps least and same-melody unison defeats every system.}
\label{tab:esmuc_mvox}
\end{table*}

\section{Listening-Test Details}
\label{app:mushra_protocol}
The perceptual results use a MUSHRA-style test on a 0--100 scale, where raters judge quality and naturalness relative to a clean reference. Each trial presents the hidden reference, a mixture anchor, and the four separators as unlabeled stimuli, and the presentation order is randomized independently per trial. The test covers fifteen mixtures, eight with two voices and seven with three, each presented in six conditions and rated by eleven volunteers. As a reliability screen, raters whose mean hidden-reference rating falls below 80 would be excluded post hoc. No rater fell below that threshold, so all eleven are included.

ConvTasNet and SepFormer emit only two sources, and beyond two voices their surplus cell is silent and is excluded from their per-condition means, which leaves those two systems scored on fewer items at higher voice counts. The two-voice subset, where every system produces output, is the direct comparison reported in the main text. Scores are aggregated as a per-rater mean per condition and then a mean $\pm$ SEM across raters. Significance uses the paired Wilcoxon signed-rank test on per-rater means for the pre-specified comparison of VESPA against TF-GridNet. We additionally report Cohen's $d_z$ and a 95\% bootstrap confidence interval (10{,}000 resamples) for that difference. Over the eleven raters VESPA scores $61.1$ against $52.6$ for TF-GridNet, an $8.5$-point gap with a 95\% confidence interval of $4.4$ to $12.5$, $1.17$ of $d_z$ and $0.007$ of $p$. The hidden reference scores $94.7$ and the mixture anchor $26.5$. On the two-voice subset the gap narrows to $5.4$ points at $0.18$ of $p$.

This is a supporting perceptual check rather than a fully controlled MUSHRA study. Participation was voluntary and anonymous, and rater musical or audio expertise, headphone model, and listening environment were not formally controlled or recorded. We therefore rely on the reliability screen, the anchor and hidden-reference sanity checks, the effect size, and the confidence interval rather than on a formal panel specification.

\section{MUSHRA Scores by Corpus}
\label{app:mushra_corpus}
Table~\ref{tab:mushra_full} lists the full MUSHRA scores overall and by voice count, and Table~\ref{tab:mushra_corpus} breaks them down by the three clean-reference corpora, pooled over the eleven raters. VESPA rates above the in-domain TF-GridNet and well above the speech separators on every corpus.

\begin{table}[!htbp]
\centering
\small
\setlength{\tabcolsep}{4pt}
\begin{tabular}{@{}lccc@{}}
\toprule
& Overall & $V{=}2$ & $V{=}3$ \\
\midrule
Hidden reference & $94.7{\pm}1.9$ & $93.9{\pm}2.2$ & $95.5{\pm}1.8$ \\
\midrule
VESPA & $\mathbf{61.1}{\pm}4.3$ & $\mathbf{63.5}{\pm}3.6$ & $\mathbf{58.1}{\pm}5.3$ \\
TF-GridNet & $52.6{\pm}4.8$ & $58.2{\pm}4.5$ & $46.3{\pm}5.6$ \\
SepFormer & $40.2{\pm}4.8$ & $42.0{\pm}5.2$ & $37.1{\pm}4.8$ \\
ConvTasNet & $28.4{\pm}4.7$ & $28.0{\pm}4.4$ & $28.7{\pm}5.1$ \\
Anchor (mixture) & $26.5{\pm}6.6$ & $27.2{\pm}6.4$ & $25.7{\pm}7.0$ \\
\bottomrule
\end{tabular}
\caption{MUSHRA scores overall and by voice count (mean $\pm$ SEM across $11$ raters, as in Figure~\mref{fig:mushra} of the main paper). ConvTasNet and SepFormer are scored on their non-silent cells only.}
\label{tab:mushra_full}
\end{table}

\begin{table}[!htbp]
\centering
\small
\begin{tabular}{@{}lccc@{}}
\toprule
& jaCappella & ACappellaSet & CSD \\
\midrule
Hidden reference & 96 & 96 & 92 \\
\midrule
VESPA & \textbf{61} & \textbf{66} & \textbf{57} \\
TF-GridNet & 49 & 55 & 54 \\
SepFormer & 42 & 45 & 33 \\
ConvTasNet & 38 & 27 & 22 \\
Anchor (mixture) & 26 & 27 & 26 \\
\bottomrule
\end{tabular}
\caption{MUSHRA by corpus on clean-reference corpora within 0--100 of mean by $11$ raters.}
\label{tab:mushra_corpus}
\end{table}

\section{MUSHRA Scores by Voice Count}
\label{app:mushra_byvoice}
\begin{figure}[!htbp]
\centering
\includegraphics[width=0.92\columnwidth]{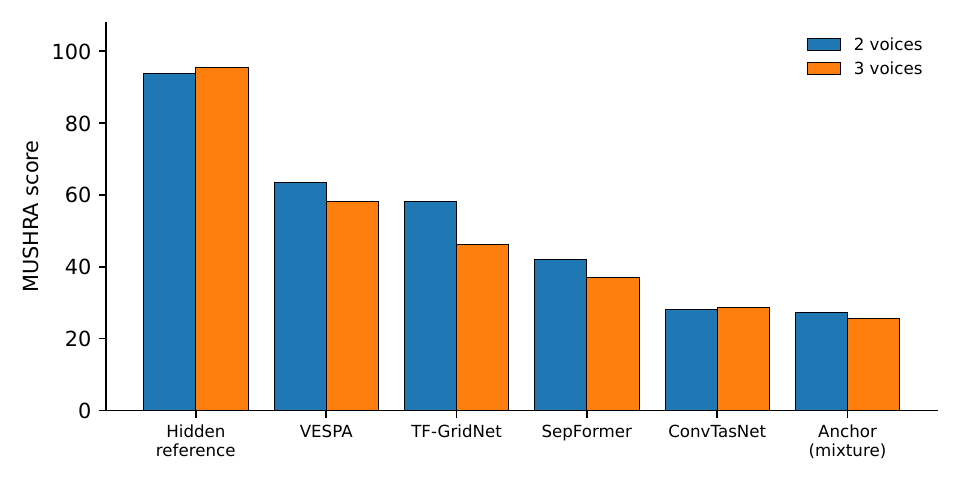}
\caption{MUSHRA perceptual quality by voice count ($n{=}11$ raters, six conditions). VESPA and the in-domain TF-GridNet are close at two voices, but VESPA pulls clearly ahead at three voices while the speech separators stay far below, mirroring the SI-SDR trend.}
\label{fig:mushra_byvoice}
\end{figure}

Figure~\ref{fig:mushra_byvoice} breaks the MUSHRA scores down by voice count. The polyphony trend mirrors the SI-SDR pattern: VESPA and TF-GridNet are close at two voices and VESPA pulls clearly ahead at three, while the speech separators stay far below at both counts.

\section{Head-Capacity Sweep}
\label{app:capacity}
Widening the non-temporal mask head brings diminishing returns. Each doubling of the hidden width adds only a fraction of a decibel while the trainable parameter count grows steeply, so a width of $512$ already captures most of the achievable quality, as shown in Table~\ref{tab:capacity}. We therefore keep the small head and spend the extra budget on the temporal module instead, which provides a larger improvement per added parameter.

\begin{table}[!htbp]
\centering
\small
\setlength{\tabcolsep}{3pt}
\begin{tabular}{@{}lcccccc@{}}
\toprule
Hidden & Params & SI-SDR & $V$2 & $V$3 & $V$4 & $V$5 \\
\midrule
512 & 2.8\,M & 8.3 & 11.8 & 7.5 & 4.6 & 1.3 \\
1024 & 5.5\,M & 8.5 & 11.9 & 7.6 & 4.7 & 1.4 \\
2048 & 11.0\,M & 8.6 & 12.1 & 7.7 & 4.7 & 1.5 \\
4096 & 22.1\,M & 8.7 & 12.3 & 7.7 & 4.7 & 1.4 \\
\bottomrule
\end{tabular}
\caption{Mask-head capacity sweep without the temporal module (all 494 30-second segments of the 260 jaCappella test mixtures, final epoch, SI-SDR in dB). Parameters count the trainable head only, and the transcriber is 19\,million throughout. Quality saturates with diminishing returns per doubling.}
\label{tab:capacity}
\end{table}

\section{Reference-Free Deployment Details}
\label{app:deploy}
Table~\ref{tab:deploy} details the reference-free deployment. Each recording is split into 10-second windows and separated per window, and the L2-normalized per-slot timbre embeddings are pooled across windows and clustered with spherical (cosine) $k$-means for 20 iterations. The number of clusters $k$ is set to the voice count $V$, which VESPA can itself estimate to within an MAE of $0.04$ (Section~\mref{sec:count} of the main paper) but which we take as given to isolate the tracking step. Each window's slots are then assigned to the $V$ cluster identities by a Hungarian match on cosine distance, using no ground-truth labels, and each identity's audio is concatenated across windows. This re-links a voice whose slot index changes between windows and recovers the oracle per-segment assignment to within a small gap.

\begin{table}[!htbp]
\centering
\small
\begin{tabular}{@{}lc@{}}
\toprule
Assignment & full-length SI-SDR (dB) \\
\midrule
oracle (per-segment, GT-matched) & 7.75 \\
\textbf{reference-free (timbre, no GT)} & \textbf{6.62} \\
\quad gap & 1.13 \\
tracking purity & 0.89 \\
\bottomrule
\end{tabular}
\caption{Reference-free deployment versus oracle assignment (all 260 jaCappella test mixtures, 10-second segments, final-epoch head). Reference-free tracks voices by timbre with no ground truth.}
\label{tab:deploy}
\end{table}

\section{Variable-Count Threshold Sensitivity}
\label{app:count_sensitivity}
The active-slot threshold (a slot is active when its output RMS exceeds $\tau$ times the loudest slot's RMS) is a single fixed value $0.15$ of $\tau$, not tuned per split. Table~\ref{tab:count_sensitivity} sweeps $\tau$ over the test mixtures: count MAE stays within $0.04$--$0.09$ and exact-count accuracy within $0.92$--$0.96$ across the range, indicating that the detection metrics are not sensitive to the exact threshold, and no threshold produces a spurious slot.

\begin{table}[!htbp]
\centering
\small
\begin{tabular}{@{}lcccc@{}}
\toprule
$\tau$ & 0.10 & 0.15 & 0.20 & 0.25 \\
\midrule
Count MAE & 0.04 & 0.04 & 0.04 & 0.09 \\
Exact-count acc. & 0.96 & 0.96 & 0.96 & 0.92 \\
Missed voices (of 1{,}425) & 19 & 19 & 22 & 43 \\
Spurious slots & 0 & 0 & 0 & 0 \\
\bottomrule
\end{tabular}
\caption{Variable-count detection versus the active-slot RMS threshold $\tau$ (all 494 30-second segments of the 260 jaCappella test mixtures, final-epoch head). The metrics are stable over the swept range.}
\label{tab:count_sensitivity}
\end{table}

\section{Transcriber Pitch Accuracy}
\label{app:pitch_byv}
Table~\ref{tab:pitch_byv} compares the frozen transcriber with VoasCNN and VoasCLSTM on the 260 jaCappella test mixtures (30-second tiles, per-voice pitch F1 at 50 cents, mixture-averaged). The Voas models are given their best activation threshold ($0.15$) and the true voice count; their four SATB outputs are assigned to the references by score-maximizing matching, and at five voices the unassigned voice is scored against the first output.

\begin{figure}[!htbp]
\centering
\includegraphics[width=\columnwidth]{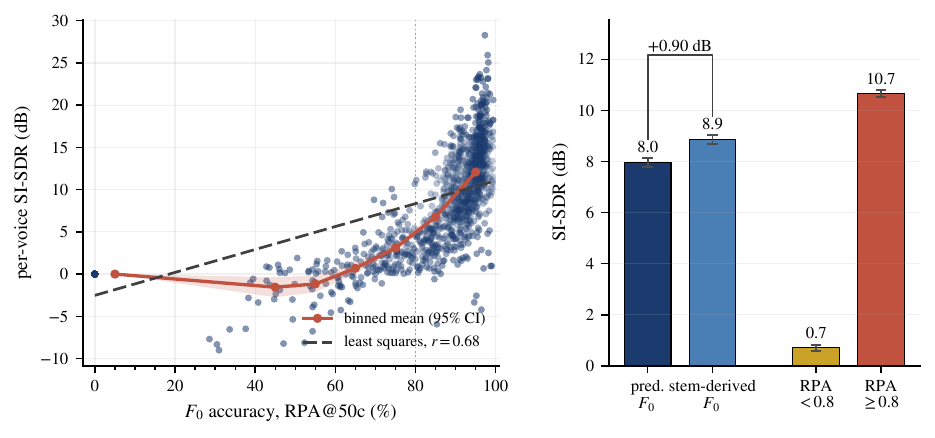}
\caption{$F_0$ accuracy governs separation (all 1{,}425 voices in the 494 30-second segments of the 260 jaCappella test mixtures, final-epoch head). Left: per-voice SI-SDR versus transcriber pitch accuracy (RPA@50c), $0.68$ of $r$. Right: feeding the trained head a stem-derived $F_0$ comb gains $+0.9$\,dB. Accurately tracked voices (RPA${\ge}0.8$) are separated 9.9\,dB better than poorly tracked ones.}
\label{fig:f0sisdr}
\end{figure}

Figure~\ref{fig:f0sisdr} relates per-voice SI-SDR to the transcriber's pitch accuracy, as summarized in Section~\mref{sec:error_analysis} of the main paper.

\begin{table}[!htbp]
\centering
\small
\setlength{\tabcolsep}{4pt}
\begin{tabular}{@{}lccccc@{}}
\toprule
Model & all & $V$2 & $V$3 & $V$4 & $V$5 \\
\midrule
VoasCNN & .588 & .650 & .570 & .532 & .432 \\
VoasCLSTM & .654 & .760 & .603 & .584 & .444 \\
M0TET (frozen transcriber) & \textbf{.870} & \textbf{.932} & \textbf{.874} & \textbf{.801} & \textbf{.539} \\
\bottomrule
\end{tabular}
\caption{Per-voice pitch F1@50c on the 260 jaCappella test mixtures by voice count (100, 100, 50 and 10 mixtures for $V{=}2$--$5$; standard errors $\le .018$).}
\label{tab:pitch_byv}
\end{table}

\end{document}